\documentclass[12pt]{article}
\usepackage[T1]{fontenc}
\usepackage[utf8]{inputenc}
\usepackage[letterpaper,hmargin=1in,textheight=9.25in,vcentering]{geometry}
\usepackage{amsmath}
\usepackage{newpxtext,newpxmath}
\usepackage{textcomp}
\usepackage{microtype}
\usepackage{graphicx}
\usepackage{booktabs,multirow}
\usepackage[font=small,labelfont=bf,labelsep=period,skip=8pt]{caption}
\usepackage[compact]{titlesec}
\usepackage{enumitem}
\usepackage{cite}
\usepackage{xcolor}
\definecolor{link}{HTML}{1F4E8C}
\usepackage[colorlinks=true,allcolors=link]{hyperref}
\hypersetup{pdftitle={X2V: Deformable 2D/3D Registration from Intraoperative X-ray to Volume via Motion Manifold Learning},pdfauthor={Siddharth Mangipudi, Naren Akash, P. J. Narayanan}}

\titleformat{\section}{\Large\bfseries}{\thesection}{0.6em}{}
\titleformat{\subsection}{\large\bfseries}{\thesubsection}{0.6em}{}
\titlespacing*{\section}{0pt}{2.6ex plus .6ex minus .2ex}{1.1ex}
\titlespacing*{\subsection}{0pt}{2.0ex plus .5ex minus .2ex}{0.8ex}
\setlist[itemize]{leftmargin=1.4em,itemsep=2pt,parsep=0pt,topsep=2pt}
\renewenvironment{abstract}%
  {\begin{list}{}{\leftmargin=0.25in\rightmargin=\leftmargin}\item\relax{\centering\large\bfseries Abstract\par}\medskip}%
  {\end{list}}

\newcommand{\doi}[1]{\url{https://doi.org/#1}}
\let\oldthebibliography\thebibliography
\renewcommand{\thebibliography}[1]{\oldthebibliography{#1}\setlength{\itemsep}{2.5pt}\setlength{\parsep}{0pt}\setlength{\parskip}{0pt}\interlinepenalty=10000}

\begin{document}

\begin{center}
{\LARGE\bfseries X2V: Deformable 2D/3D Registration from\\[3pt] Intraoperative X-ray to Volume via\\[3pt] Motion Manifold Learning\par}
\vspace{11pt}
{\large Siddharth Mangipudi\textsuperscript{1}\qquad Naren Akash\textsuperscript{1,2}\qquad P.~J.~Narayanan\textsuperscript{1}\par}
\vspace{5pt}
{\normalsize \textsuperscript{1}International Institute of Information Technology, Hyderabad, India\\
\textsuperscript{2}AIG Hospitals, Hyderabad, India\par}
\vspace{3pt}
{\footnotesize \texttt{siddharth.mangipudi@research.iiit.ac.in}, \texttt{naren.akash@aighospitals.com}, \texttt{pjn@iiit.ac.in}\par}
\end{center}
\vspace{-4pt}

\begin{abstract}
\noindent We present X2V, a method for recovering deformable respiratory motion from a single
intraoperative X-ray in previously unseen patients, without per-patient models or
optimization. Existing single-view methods are either patient-specific or, when trained across
patients, constrain motion with a linear subspace or direct regression. X2V constrains the deformation to a respiratory
motion manifold learned from population inspiration--expiration CT and parameterized in the space of
stationary velocity fields, whose exponential yields smooth, invertible deformations. At inference, a lightweight encoder maps the input X-ray onto the
learned motion manifold in a single forward pass, without the target volume or
test-time optimization. Under leave-one-case-out evaluation on the DIR-Lab COPD cohort, X2V reduces 3D landmark error from 16.25 to 11.12 mm with one projection as input, improving on the four-view LiftReg baseline by 22\% while producing fold-free deformations, where LiftReg folds on every case. The same manifold, reused unchanged, transfers to a second cohort with a different acquisition protocol, where X2V again improves on four-view LiftReg (4.70 vs 6.23 mm). These gains are driven by the learned population motion prior, which carries over to unseen patients without any patient-specific training.

\end{abstract}

\section{Introduction}

Image-guided interventions, including radiation therapy, rely on a preoperative volume, a CT or MRI acquired beforehand, to localize anatomical targets during treatment. Acquiring a full 3D volume during the procedure is rarely feasible, so the clinician works from live 2D projections (such as X-ray or fluoroscopy) and must align each projection with the planning scan in real time. This alignment of a treatment-time projection to a preoperative volume is a 2D/3D registration task~\cite{markelj2012review}. The planning scan captures one respiratory state, but the patient continues to breathe and the projection acquired during the procedure shows a different one, with thoracic soft tissue displaced by several centimeters. This motion displaces the target from its planned position, widening the margins needed to treat it safely. A projection does not uniquely determine this motion, because an X-ray integrates the anatomy along each ray and many 3D states produce the same image. The recovery of this motion is therefore ill-posed.

Existing methods resolve this ambiguity by restricting the space of admissible deformations. These restrictions differ in the number of projections required, whether training is patient-specific and the class of motion they can represent. The most restrictive is a rigid pose, which DiffPose recovers accurately on bony anatomy~\cite{gopalakrishnan2024diffpose}, but a rigid transform follows the bulk motion of the anatomy and not its change in shape. Deformable 3D/3D registration recovers the full deformation, but it requires a second volume the procedure does not provide~\cite{balakrishnan2019voxelmorph}. PolyPose constrains the deformation to per-bone rigid transforms, optimized against multiple calibrated X-ray views and interpolates soft-tissue motion from the skeleton where enough bone anchors the warp~\cite{gopalakrishnan2025polypose}. LiftReg is our closest baseline, evaluated on cross-patient lung 4D-CT, but it restricts the deformation to a linear PCA subspace and needs a limited-angle, multi-view acquisition~\cite{tian2022liftreg}.

Recovering soft-tissue deformation from a single projection has required balancing the strength of the motion prior against generalization across patients. Patient-specific methods learn an expressive motion model but require a dedicated 4D-CT acquisition and a separately trained network for each patient~\cite{hindley2025voxelmap,lecomte2023cnn}. Methods that instead generalize across patients constrain the deformation through either a linear PCA subspace~\cite{tian2022liftreg} or direct deformation regression~\cite{miura2022deep}. X2V removes this trade-off by learning a nonlinear population motion manifold that transfers to previously unseen patients from their planning CTs alone while preserving diffeomorphic structure.

We hypothesize that respiratory motion across patients lies near a shared low-dimensional manifold, which we estimate from deformation fields across a cohort of inspiration--expiration CT pairs and test on patients unseen during training. A variational autoencoder (VAE) parameterizes the manifold in the space of stationary velocity fields (SVF), so that every point decodes to a smooth and invertible deformation through the group exponential map~\cite{arsigny2006log,ashburner2007fast}. At inference, a lightweight encoder maps an input X-ray to a point on the manifold in one forward pass, and the deformation follows without the target volume or test-time optimization~\cite{jena2024deep}. A single model therefore generalizes to previously unseen patients, without the patient-specific 4D-CT and training that motion-specific methods require.

\smallskip
\begin{samepage}
\noindent In summary, we make the following contributions.
\nopagebreak
\begin{itemize}
  \item We present X2V, a \textit{single-view} deformable 2D/3D registration framework that recovers soft-tissue respiratory motion in patients \textit{unseen during training} by constraining it to a learned nonlinear population motion manifold.
  \item We model respiratory motion as a \textit{population manifold} of SVFs, replacing the linear subspaces and per-patient priors of prior work.
  \item We train X2V with dense 3D velocity fields as \textit{privileged supervision}, available only at training time, so inference takes one projection and the planning CT as input.
  \item We validate X2V under leave-one-case-out evaluation on the DIR-Lab COPD and 4D-CT cohorts, where X2V, with one projection as input, improves on four-view LiftReg by 22\% and 25\% in 3D landmark error, with no folding on any case.
\end{itemize}
\end{samepage}

\section{Method}

\begin{figure}[t]
\centering
\includegraphics[width=\textwidth]{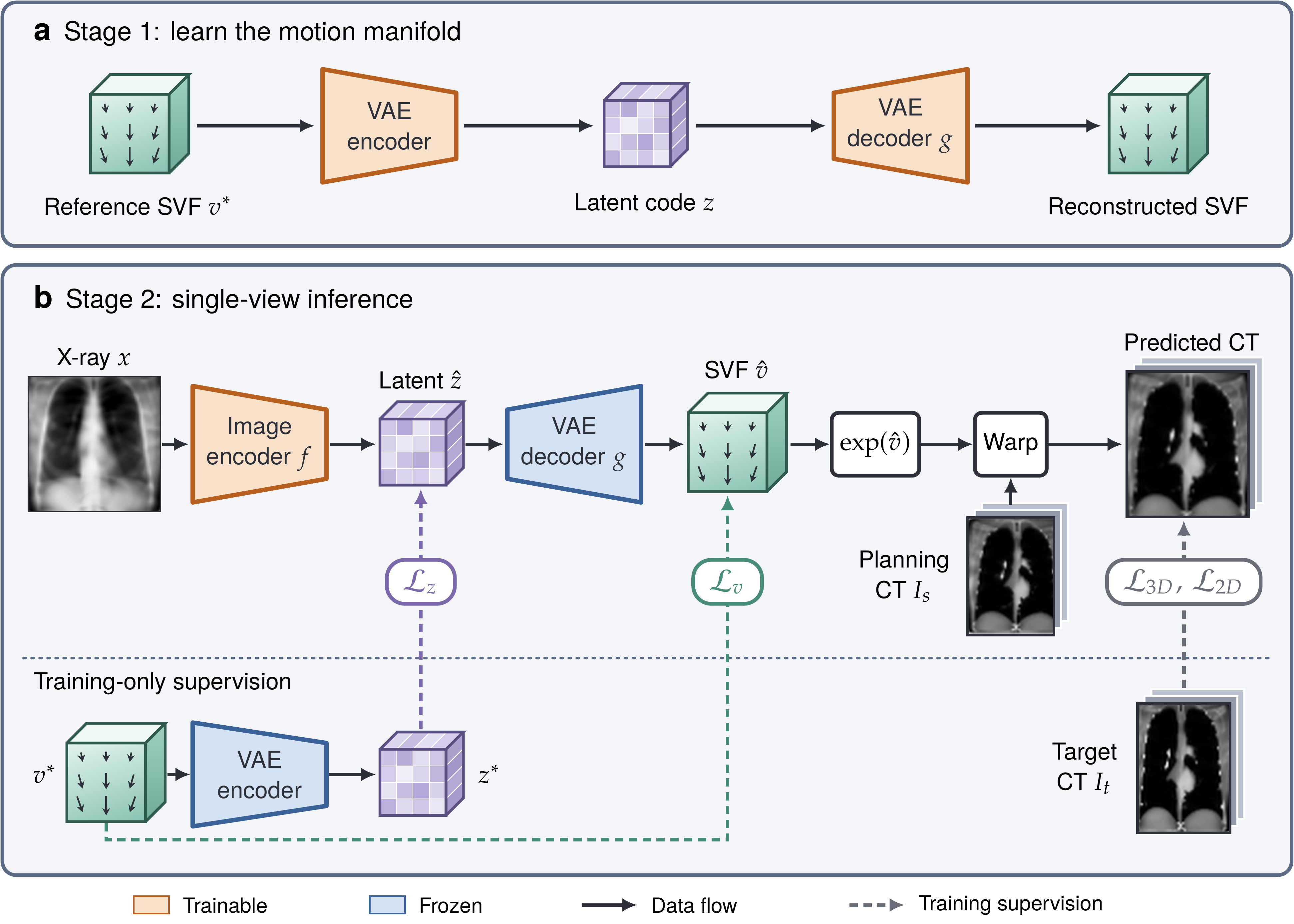}
\caption{X2V. \textbf{(a)}~A VAE is trained on population SVFs and frozen.
\textbf{(b)}~The image encoder maps a single DRR onto the manifold, supervised by the
reference velocity field through the frozen encoder. At inference, one projection and the planning CT suffice. Colors and arrows on the volumes are illustrative.}
\label{fig:architecture}
\end{figure}

\subsection{Problem Formulation}
\label{subsec:formulation}

Let $I_s:\Omega\to\mathbb{R}$ be the source volume, the preoperative CT at the
inspiration state and let $I_t:\Omega\to\mathbb{R}$ be the target volume at a
different respiratory state. At treatment time $I_t$ is not available and is
observed only through a single projection, $x = \mathcal{P}_\theta(I_t)$,
where $\mathcal{P}_\theta$ is the calibrated X-ray projection operator at pose
$\theta$. Our goal is to estimate the deformation $\phi:\Omega\to\Omega$ that aligns the source with
the target observed in $x$. We assume the pose $\theta$ is known from the calibrated
imaging geometry and inject pose jitter during training to reduce sensitivity to
residual pose error.
 A single projection does not determine $\phi$, because many deformations reproduce
the same image. We therefore do not regress a displacement field directly. Instead,
we constrain $\phi$ to a learned population manifold of respiratory deformations and
recover it as the group exponential of an SVF
$v:\Omega\to\mathbb{R}^3$,
$\phi = \exp(v)$,
where $\exp$ is the Lie group exponential, developed in
Section~\ref{subsec:manifold}. Warping the source by $\phi^{-1}$ resamples $I_s$ onto
the target grid.

\subsection{Learning the Respiratory Motion Manifold}
\label{subsec:manifold}

We learn a population prior over respiratory motion as a nonlinear latent manifold. Each inspiration--expiration
pair is deformably registered to estimate an SVF $v^\ast$. These fields form the training set for a VAE, whose encoder maps $v^\ast$ to a latent code $z$. After training, the decoder $g$ parameterizes the learned motion manifold, mapping every latent code to a velocity field $v = g(z)$, which is exponentiated to the deformation $\phi = \exp(v)$. The KL term regularizes the posterior toward an isotropic Gaussian, so nearby codes decode to similar velocity fields and the decoder is a continuous map from latent space to SVFs. The manifold is estimated from inspiration–expiration pairs, so it captures population variation in the direction and amplitude of end-to-end respiratory motion; we do not claim it resolves the within-cycle trajectory of an individual patient.

We model respiratory motion in the space of velocity fields rather than
displacements. In the continuous setting, exponentiating an SVF
yields a smooth, invertible transformation with a positive Jacobian determinant, so
the resulting warp is fold-free. Because the transformation is resampled on a discrete voxel grid, we report empirical Jacobian statistics in Section~\ref{sec:experiments}. We structure the latent as a spatial tensor $z \in \mathbb{R}^{3\times4\times4\times4}$
rather than a flat vector, which keeps the decoder fully convolutional and
preserves a coarse correspondence between latent positions and the location
of motion. We treat this as a design choice rather than a source of accuracy
(Section~4).

Exact exponentiation of an SVF is intractable, so we
approximate it by scaling and squaring~\cite{arsigny2006log,ashburner2007fast}. We scale the velocity to $u_0 = 2^{-K} v$ and square the resulting displacement $K$ times, $u_{k+1} = u_k + u_k \circ (\mathrm{id} + u_k)$, to approximate the diffeomorphic transformation $\hat\phi = \mathrm{id} + u_K \approx \exp(v)$.

\subsection{Single-View Inference}
\label{subsec:inference}

At inference, we recover the respiratory deformation from a single intraoperative
X-ray. An image encoder $f$ maps the projection $x$ to a latent code $\hat z = f(x)$
on the learned motion manifold. The frozen VAE decoder maps $\hat z$ to a stationary
velocity field $\hat v = g(\hat z)$, which is exponentiated to obtain the deformation
$\hat\phi$; only the image encoder is trained, while the manifold learned in the
previous stage stays fixed. Warping the planning CT with $\hat\phi^{-1}$ yields the
estimated target anatomy $I_s \circ \hat\phi^{-1}$:
\[
  x \;\rightarrow\; \hat z \;\rightarrow\; \hat v \;\rightarrow\; \hat\phi
  \;\rightarrow\; I_s \circ \hat\phi^{-1}.
\]

The image
encoder estimates only the latent coordinates on the manifold, reducing the
prediction from millions of voxel-wise unknowns to a compact latent code. Keeping the
decoder fixed constrains every prediction to the learned motion manifold, which
regularizes the otherwise ill-posed single-view problem and makes it feasible to
recover the deformation from one projection. Inference requires only a single forward
pass, using the planning CT and one X-ray, without a target volume or test-time
optimization.

\subsection{Two-Stage Training with Privileged Supervision}
\label{subsec:training}

We train X2V in two stages. In the first stage, the VAE is trained on the population
of stationary velocity fields with the standard reconstruction and Kullback--Leibler (KL) objectives,
after which the decoder $g$ is frozen and defines the motion manifold used
throughout.  In the second stage, we
train the image encoder $f$ to map a projection onto this manifold. The second stage follows the learning-using-privileged-information (LUPI) paradigm:
signals available only during training supervise the image encoder, while inference
receives a single projection. For each training pair we have the target volume $I_t$,
its projection, and a reference velocity field $v^\ast$ with its integrated
displacement $u^\ast$, estimated by deformable 3D/3D registration. The image encoder
is supervised by
\[
  \mathcal{L} =
  \underbrace{\lambda_{2D}\,\mathcal{L}_{2D} + \lambda_{3D}\,\mathcal{L}_{3D}\vphantom{\mathcal{L}_{J}}}_{\text{image similarity}}
  + \underbrace{\lambda_{v}\,\mathcal{L}_{v} + \lambda_{z}\,\mathcal{L}_{z}\vphantom{\mathcal{L}_{J}}}_{\text{privileged supervision}}
  + \underbrace{\lambda_{s}\,\mathcal{L}_{s} + \lambda_{J}\,\mathcal{L}_{J}\vphantom{\mathcal{L}_{J}}}_{\text{regularization}} .
\]

The image terms match appearance: $\mathcal{L}_{2D}$ compares the projection of the
warped source with the target projection, and $\mathcal{L}_{3D}$ compares the warped
source volume with $I_t$, within the lung region. The privileged terms provide dense
3D supervision from the reference motion: $\mathcal{L}_{v}$ penalizes deviation of the
predicted velocity and its integrated displacement from $v^\ast$ and $u^\ast$, and
$\mathcal{L}_{z}$ supervises the predicted latent against the encoding of $v^\ast$, so
the encoder is driven toward the manifold coordinates that generated the reference
motion. The regularizers $\mathcal{L}_{s}$ and $\mathcal{L}_{J}$ penalize spatial
roughness and negative Jacobian determinants. This dense 3D supervision helps resolve
ambiguities that image similarity alone cannot, yet is required only during training, not at inference.

\section{Experiments}
\label{sec:experiments}

\subsection{Datasets}

The respiratory motion manifold is learned from 87 inspiration--expiration CT pairs of
the Lung250M-4B training split~\cite{falta2023lung250m}, each deformably registered to
estimate a reference SVF. We evaluate on two held-out cohorts,
neither of which is used to fit the manifold. The first is the ten DIR-Lab
COPDgene cases~\cite{castillo2013}, large-motion inspiration--expiration
breath-hold pairs. The second is the ten DIR-Lab 4D-CT
cases~\cite{castillo2009}, an independent dataset from a different acquisition protocol (4D-CT phase pairs rather than breath-hold) and different disease population, which we register between the maximum-inhalation (T00) and
maximum-exhalation (T50) phases to match the inspiration--expiration registration
setting used throughout this work. Each case provides 300 annotated landmarks.

\subsection{Protocol and Metrics}

The motion manifold is trained once before leave-one-case-out evaluation and remains
fixed across all folds. For each fold, a separate image encoder is trained on the nine training cases and
evaluated on the held-out case. We report five metrics: 3D landmark mean target registration
error (mTRE), 2D projected landmark mTRE, whole-lung Dice, volumetric normalized
cross-correlation (NCC), and the fraction of voxels with non-positive Jacobian
determinant inside the lung. Per-case values are averaged over the evaluation views,
and statistics are paired at the case level: we report bootstrap 95\% confidence
intervals and one-sided Wilcoxon signed-rank tests over the ten cases, not over
views.

\subsection{Rendering and Baselines}

Following LiftReg~\cite{tian2022liftreg} and prior learning-based 2D/3D
registration~\cite{gopalakrishnan2024diffpose,gopalakrishnan2025polypose}, we render
$256\times256$ digitally reconstructed radiographs (DRRs) from CT with a differentiable
renderer~\cite{gopalakrishnan2022diffdrr}. Projection views are sampled from clinically motivated poses with jittered oblique
perturbations ($5^\circ$ angular, 10~mm in-plane, 20~mm depth;~Section~\ref{subsec:formulation}).

The two scans of each pair share a coordinate frame and the pose is calibrated, so the identity transform is the no-deformation reference; we report it as Before Registration to quantify the motion each method must recover. LiftReg~\cite{tian2022liftreg} is our
principal deformable baseline: like X2V, it learns a population motion prior from
respiratory CT, but represents it as a 65-component linear PCA basis of displacement
fields rather than a nonlinear velocity-field manifold. Both priors are learned from the same 87-pair training set. LiftReg operates in its original four-projection setting, whereas X2V
uses a single projection.

\subsection{Implementation}
\label{subsec:impl}

Reference velocity fields $v^\ast$ are estimated by VoxelMorph++ \cite{heinrich2022voxelmorphpp} followed by SVF fitting. The image
encoder is a ResNet-18 with GroupNorm replacing BatchNorm and a spatial latent
predictor; the frozen decoder integrates the latent
with $K=7$ scaling-and-squaring steps. Each fold renders 57 views per training case
(513 projections) and 50 per held-out case, and the encoder is trained for one epoch.
The objective uses $\lambda_{2D}=0.25$, $\lambda_{3D}=1.0$, $\lambda_{v}=1.0$,
$\lambda_{z}=0.10$, $\lambda_{s}=0.2$, $\lambda_{J}=0.1$. Inference recovers one
registration from a single projection in 0.47s on a single NVIDIA RTX 6000 Ada GPU.

\section{Results and Discussion}

\begin{table}[t]
\centering
\caption{Registration accuracy under leave-one-case-out evaluation.
Values are macro mean $\pm$ sample standard deviation over the ten folds. Fold\% is measured inside the target-lung mask; best mean per column
is shown in bold.}
\label{tab:main}
\small
\setlength{\tabcolsep}{3.5pt}
\newcommand{\tblsd}[1]{\hspace{0.15em}{\scriptsize$\pm\,#1$}}

\begin{tabular}{llccccc}
\toprule
Cohort & Method
& 3D mTRE~$\downarrow$
& 2D mTRE~$\downarrow$
& Dice~$\uparrow$
& NCC~$\uparrow$
& Fold\%~$\downarrow$ \\
\midrule

\multirow{4}{*}{COPD}
 & Before Registration
 & 16.25 \tblsd{3.84}
 & 15.96 \tblsd{4.07}
 & 0.758 \tblsd{0.084}
 & \textbf{0.216} \tblsd{0.103}
 & --- \\

 & LiftReg (4 views)
 & 14.24 \tblsd{4.11}
 & 13.98 \tblsd{4.42}
 & 0.835 \tblsd{0.045}
 & 0.190 \tblsd{0.055}
 & 0.47 \tblsd{0.29} \\

 & LiftReg (1 view)
 & 13.85 \tblsd{4.26}
 & 13.55 \tblsd{4.54}
 & 0.837 \tblsd{0.051}
 & 0.200 \tblsd{0.064}
 & 1.08 \tblsd{0.71} \\

 & \textbf{X2V (1 view)}
 & \textbf{11.12} \tblsd{3.89}
 & \textbf{10.89} \tblsd{4.09}
 & \textbf{0.842} \tblsd{0.052}
 & 0.210 \tblsd{0.058}
 & \textbf{0.00} \tblsd{0.00} \\

\midrule

\multirow{4}{*}{DIR-Lab}
 & Before Registration
 & 8.51 \tblsd{3.33}
 & 8.89 \tblsd{3.55}
 & 0.909 \tblsd{0.029}
 & 0.595 \tblsd{0.124}
 & --- \\

 & LiftReg (4 views)
 & 6.23 \tblsd{2.41}
 & 6.08 \tblsd{2.65}
 & 0.921 \tblsd{0.024}
 & 0.605 \tblsd{0.121}
 & 0.40 \tblsd{0.40} \\

 & LiftReg (1 view)
 & 9.02 \tblsd{2.62}
 & 8.88 \tblsd{2.81}
 & 0.897 \tblsd{0.030}
 & 0.482 \tblsd{0.139}
 & 0.54 \tblsd{1.11} \\

 & \textbf{X2V (1 view)}
 & \textbf{4.70} \tblsd{2.44}
 & \textbf{4.66} \tblsd{2.56}
 & \textbf{0.933} \tblsd{0.025}
 & \textbf{0.709} \tblsd{0.135}
 & \textbf{0.00} \tblsd{0.00} \\

\bottomrule
\end{tabular}
\end{table}

\begin{figure}[t]
\centering
\includegraphics[width=\textwidth]{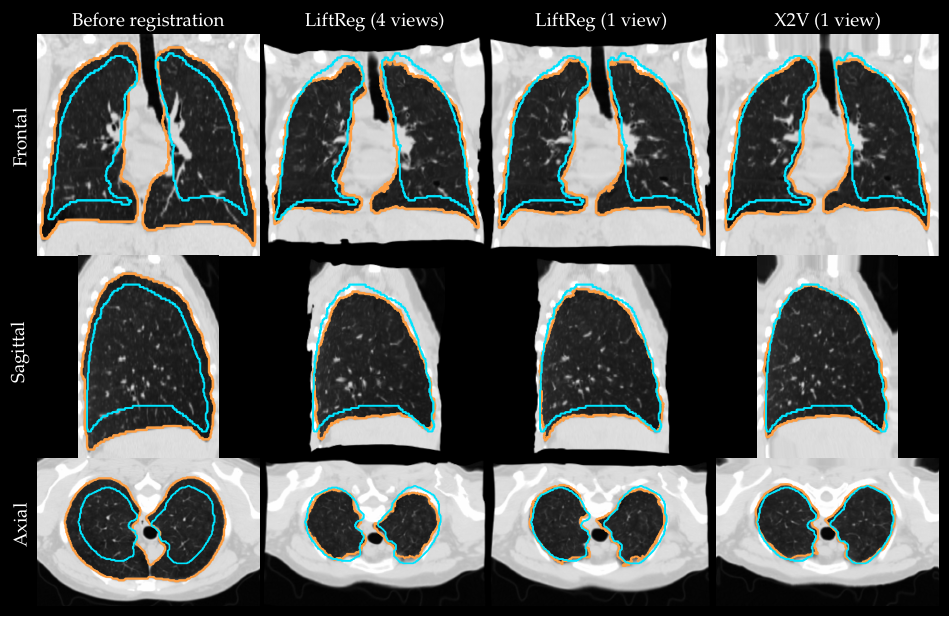}
\caption{Lung alignment on COPD6. Warped and target lung-mask contours at frontal AP (slice 89), sagittal (slice 71), and axial (slice 204) views. Orange denotes the warped inspiration mask and cyan denotes the expiration target mask. The target contour is overlaid in every column. COPD6 was chosen for illustration and is the case with the largest relative improvement for X2V.}
\label{fig:contours}
\end{figure}

\begin{figure}[t]
\centering
\includegraphics[width=\textwidth]{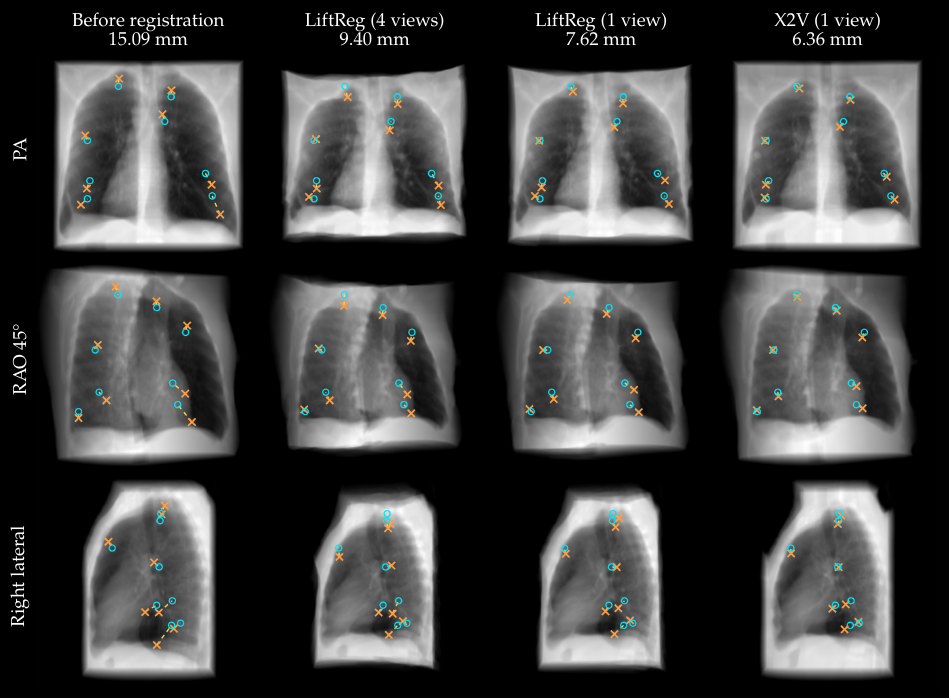}
\caption{Landmark correspondence on COPD6, projected onto PA, 45\textdegree\ right-anterior-oblique (RAO), and right-lateral DRRs. Orange crosses are warped landmarks, cyan circles are target landmarks, and yellow dashed segments show the residual error. Header values report whole-volume 3D mTRE for the displayed example.}
\label{fig:landmarks}
\end{figure}

On the COPD cohort, the unregistered pairs carry a mean 3D landmark error of 16.25 mm, which X2V lowers to 11.12 mm from a single projection (Table~\ref{tab:main}). Figures~\ref{fig:contours} and~\ref{fig:landmarks} show an example.
This $31.6\%$
reduction holds across all ten cases ($5$--$56\%$ per case, no regression; Wilcoxon
$p<0.001$, $95\%$ CI $[3.17, 7.10]$~mm), and it extends to whole-lung Dice ($0.758$ to
$0.842$). LiftReg reaches $14.24$~mm and
$0.835$ Dice with four projections; from a single projection X2V improves on both,
lowering error by a further $22\%$ and raising Dice to $0.842$. This gain reflects the strength of the respiratory-motion prior
provided by the learned nonlinear motion manifold.

Beyond landmark accuracy, a deformation must be invertible to be physically plausible.
X2V produces no negative-Jacobian voxels inside the lung on any COPD case, whereas
LiftReg folds on every case. Removing the Jacobian penalty leaves the folding fraction at zero
(Table~\ref{tab:ablation}), so fold-free deformation arises from the velocity-field
parameterization rather than the regularizer.

We next test whether the motion manifold generalizes to a separate cohort (DIR-Lab 4D-CT), reusing the manifold unchanged and refitting only the
image encoder per fold. Here the initial error is smaller, 8.51 mm, which X2V reduces to 4.70 mm, again ahead of four-view LiftReg (6.23 mm), alongside a rise in Dice from 0.909 to 0.933 and no folding
(Table~\ref{tab:main}). The manifold therefore transfers across acquisition protocol and disease population.

\begin{table}[t]
\centering
\caption{COPD ablations after one training epoch. Left: latent representation
(Sp.: spatial). Right: objective terms, ordered by effect on 3D mTRE
($-$X: term X removed). All configurations yield 0.00\% lung folding.}
\label{tab:ablation}
\small
\begin{minipage}[t]{0.46\linewidth}
\centering
\setlength{\tabcolsep}{5pt}
\begin{tabular}[t]{lcc}
\toprule
Latent & mTRE~$\downarrow$ & Dice~$\uparrow$ \\
\midrule
Direct CNN      & 16.41 & 0.760 \\
Flat 192        & 11.18 & 0.846 \\
Sp.\ 24         & 11.88 & 0.838 \\
Sp.\ 1536       & 11.28 & 0.843 \\
Sp.\ 192 (ours) & \textbf{11.12} & 0.842 \\
\bottomrule
\end{tabular}
\end{minipage}
\hfill
\begin{minipage}[t]{0.52\linewidth}
\centering
\setlength{\tabcolsep}{3pt}
\begin{tabular}[t]{lccc}
\toprule
Objective & mTRE~$\downarrow$ & Dice~$\uparrow$ &
Fold~(\%)~$\downarrow$ \\
\midrule
Full (ours)          & 11.12 & 0.842 & 0.00 \\
$-$Velocity sup.     & 12.46 & 0.819 & 0.00 \\
$-$Latent            & 11.16 & 0.841 & 0.00 \\
$-$Volumetric NCC    & 11.13 & 0.842 & 0.00 \\
$-$DRR               & 11.10 & 0.841 & 0.00 \\
$-$Smooth/Jacobian   & 11.09 & 0.840 & 0.00 \\
\bottomrule
\end{tabular}
\end{minipage}
\end{table}

We ablate the two components of X2V on COPD (Table~\ref{tab:ablation}). Replacing the
manifold with a direct CNN that regresses the deformation field collapses to the unregistered error (16.41 mm), confirming that the motion manifold, rather than the
regression architecture alone, supplies the deformation prior; the remaining variants cluster within 0.8~mm of one another. Accuracy is
insensitive both to latent size (11.12 against 11.28~mm for the
1536-dimensional spatial latent) and to whether the latent is spatially
structured (11.12 against 11.18~mm for a flat latent of the same size):
the manifold, not the latent layout, carries the prior. Within the objective, dense velocity supervision is the term that
drives accuracy: removing it raises the error from $11.12$ to $12.46$~mm and lowers
Dice from $0.842$ to $0.819$, whereas removing any other objective term changes the
landmark error by less than $0.1$~mm. We retain the remaining image-similarity and regularization terms in the full objective. The dominance of the velocity term is consistent with one training epoch being sufficient. This
supervision shapes only training; at test time the single projection remains the only
input.

At 11.12 mm the COPD residual remains well above volumetric 3D/3D registration, and subject-specific adaptation of the population prior is a natural route to closing it. The manifold is learned on inspiration-expiration pairs, so intermediate and irregular breathing remain to be evaluated. Evaluation uses digitally reconstructed
radiographs, following prior work, with real X-rays the path to
deployment. X2V shows that a learned population manifold substantially reduces landmark error in 2D/3D
registration of an unseen patient, without a patient-specific model. The single-pass prediction
draws mainly on this population prior, which illustrates how much respiratory motion a
well-learned prior can capture on its own. Making the prior more expressive, and extracting
patient-specific motion from the projection on top of it, are promising directions to build on
this result.

\section{Conclusion}

Single-view deformable registration has meant balancing a motion prior strong enough
to be accurate, which has required fitting it to the individual patient, against
generalization across patients. X2V offers a third route through a nonlinear population motion
manifold. Constraining the deformation to a learned diffeomorphic manifold restricts an
otherwise under-determined problem to plausible, fold-free motion, across patients and
without patient-specific modeling. Although demonstrated here for respiratory motion, the underlying principle may extend
beyond the lung: wherever the space of plausible deformations is low-dimensional and
can be learned from a population, such a prior may make recovery from a single projection tractable. Establishing where
that assumption holds, and how far a single view can be pushed toward clinical
accuracy, is the substantive question this work opens.

\paragraph{Disclosure of Interests.}
The authors have no competing interests to declare that are relevant to the
content of this article.

\bibliographystyle{splncs04}
{\small\bibliography{references}}

@inproceedings{gopalakrishnan2024diffpose,
  title     = {Intraoperative {2D/3D} Image Registration via Differentiable {X}-ray Rendering},
  author    = {Gopalakrishnan, Vivek and Dey, Neel and Golland, Polina},
  booktitle = {Proceedings of the IEEE/CVF Conference on Computer Vision and Pattern Recognition (CVPR)},
  pages     = {11662--11672},
  year      = {2024}
}

@inproceedings{gopalakrishnan2022diffdrr,
  title     = {Fast Auto-Differentiable Digitally Reconstructed Radiographs for Solving Inverse Problems in Intraoperative Imaging},
  author    = {Gopalakrishnan, Vivek and Golland, Polina},
  booktitle = {Workshop on Clinical Image-Based Procedures (MICCAI)},
  pages     = {1--11},
  year      = {2022},
  organization = {Springer}
}

@inproceedings{gopalakrishnan2025polypose,
  title     = {{PolyPose}: Deformable {2D/3D} Registration via Polyrigid Transformations},
  author    = {Gopalakrishnan, Vivek and Dey, Neel and Golland, Polina},
  booktitle = {Advances in Neural Information Processing Systems (NeurIPS)},
  volume    = {38},
  year      = {2025}
}

@inproceedings{tian2022liftreg,
  title     = {{LiftReg}: Limited Angle {2D/3D} Deformable Registration},
  author    = {Tian, Lin and Lee, Yueh Z. and San Jos{\'e} Est{\'e}par, Ra{\'u}l and Niethammer, Marc},
  booktitle = {Medical Image Computing and Computer Assisted Intervention (MICCAI)},
  series    = {LNCS},
  volume    = {13436},
  pages     = {207--216},
  year      = {2022},
  organization = {Springer}
}

@inproceedings{arsigny2006log,
  title     = {A Log-{E}uclidean Framework for Statistics on Diffeomorphisms},
  author    = {Arsigny, Vincent and Commowick, Olivier and Pennec, Xavier and Ayache, Nicholas},
  booktitle = {Medical Image Computing and Computer-Assisted Intervention (MICCAI)},
  pages     = {924--931},
  year      = {2006},
  organization = {Springer}
}

@article{ashburner2007fast,
  title   = {A Fast Diffeomorphic Image Registration Algorithm},
  author  = {Ashburner, John},
  journal = {NeuroImage},
  volume  = {38},
  number  = {1},
  pages   = {95--113},
  year    = {2007}
}

@article{balakrishnan2019voxelmorph,
  title   = {{VoxelMorph}: A Learning Framework for Deformable Medical Image Registration},
  author  = {Balakrishnan, Guha and Zhao, Amy and Sabuncu, Mert R. and Guttag, John and Dalca, Adrian V.},
  journal = {IEEE Transactions on Medical Imaging},
  volume  = {38},
  number  = {8},
  pages   = {1788--1800},
  year    = {2019}
}

@inproceedings{heinrich2022voxelmorphpp,
  title     = {{VoxelMorph++}: Going Beyond the Cranial Vault with Keypoint
               Supervision and Multi-channel Instance Optimisation},
  author    = {Heinrich, Mattias P. and Hansen, Lasse},
  booktitle = {Biomedical Image Registration},
  series    = {Lecture Notes in Computer Science},
  volume    = {13386},
  pages     = {85--95},
  publisher = {Springer},
  address   = {Cham},
  year      = {2022},
  doi       = {10.1007/978-3-031-11203-4_10}
}

@inproceedings{jena2024deep,
  title     = {Deep Learning in Medical Image Registration: Magic or Mirage?},
  author    = {Jena, Rohit and Sethi, Deeksha and Chaudhari, Pratik and Gee, James C.},
  booktitle = {Advances in Neural Information Processing Systems (NeurIPS)},
  volume    = {37},
  pages     = {108331--108353},
  year      = {2024}
}

@article{markelj2012review,
  title   = {A Review of {3D/2D} Registration Methods for Image-Guided Interventions},
  author  = {Markelj, Primo{\v{z}} and Toma{\v{z}}evi{\v{c}}, Dejan and Likar, Bo{\v{s}}tjan and Pernu{\v{s}}, Franjo},
  journal = {Medical Image Analysis},
  volume  = {16},
  number  = {3},
  pages   = {642--661},
  year    = {2012}
}

@inproceedings{falta2023lung250m,
  title     = {{Lung250M-4B}: A Combined {3D} Dataset for {CT}- and Point Cloud-Based Intra-Patient Lung Registration},
  author    = {Falta, Fenja and Gro{\ss}br{\"o}hmer, Christoph and Hering, Alessa and Bigalke, Alexander and Heinrich, Mattias P.},
  booktitle = {Advances in Neural Information Processing Systems (NeurIPS), Datasets and Benchmarks Track},
  volume    = {36},
  year      = {2023}
}

@article{castillo2013,
  author  = {Castillo, Richard and Castillo, Edward and Fuentes, David and
             Ahmad, Moiz and Wood, Abbie M. and Ludwig, Michelle S. and
             Guerrero, Thomas},
  title   = {A reference dataset for deformable image registration spatial
             accuracy evaluation using the {COPDgene} study archive},
  journal = {Physics in Medicine \& Biology},
  volume  = {58},
  number  = {9},
  pages   = {2861--2877},
  year    = {2013},
  doi     = {10.1088/0031-9155/58/9/2861}
}

@article{castillo2009,
  author  = {Castillo, Richard and Castillo, Edward and Guerra, Rudy and
             Johnson, Valen E. and McPhail, Travis and Garg, Amit K. and
             Guerrero, Thomas},
  title   = {A framework for evaluation of deformable image registration
             spatial accuracy using large landmark point sets},
  journal = {Physics in Medicine \& Biology},
  volume  = {54},
  number  = {7},
  pages   = {1849--1870},
  year    = {2009},
  doi     = {10.1088/0031-9155/54/7/001}
}

@article{hindley2025voxelmap,
  title   = {An Open-Source Deep Learning Framework for Respiratory Motion Monitoring and Volumetric Imaging During Radiation Therapy},
  author  = {Hindley, Nicholas and others},
  journal = {Medical Physics},
  year    = {2025},
  doi     = {10.1002/mp.18015}
}

@article{lecomte2023cnn,
  title   = {{CNN}-Based Real-Time {2D-3D} Deformable Registration from a Single {X}-ray Projection},
  author  = {Lecomte, Fran\c{c}ois and Dillenseger, Jean-Louis and Cotin, St\'ephane},
  journal = {arXiv preprint arXiv:2212.07692},
  year    = {2023}
}

@article{miura2022deep,
  title   = {{2D/3D} Deep Image Registration by Learning {3D} Displacement Fields for Abdominal Organs},
  author  = {Miura, Ryuto and Nakao, Megumi and Nakamura, Mitsuhiro and Matsuda, Tetsuya},
  journal = {arXiv preprint arXiv:2212.05445},
  year    = {2022}
}
\end{document}